\documentclass[aps,prl,floatfix,twocolumn,preprintnumbers,nofootinbib,reprint,groupedaddress,amssymb,superscriptaddress]{revtex4-1}

\usepackage{amsmath}
\usepackage{amsfonts}
\usepackage{amssymb}
\usepackage{graphicx, rotating}
\usepackage{epstopdf}
\usepackage{epsfig}
\usepackage{latexsym}
\usepackage{mathtools}
\usepackage{graphicx}
\usepackage{color}
\usepackage[dvipsnames]{xcolor}
\usepackage{amsmath,amssymb}
\usepackage{multirow}
\usepackage{array,makecell}
\usepackage[utf8]{inputenc}
\usepackage{mathrsfs}
\usepackage{bbold}
\usepackage{dsfont}

\usepackage{slashed}
\usepackage{hyperref}
\hypersetup{colorlinks, citecolor=bluscuro, linkcolor=bluscuro, urlcolor=bluscuro}
\definecolor{rossos}{cmyk}{0,1,1,0.55}
\definecolor{bluscuro}{rgb}{0.15, 0.2, .85}
\definecolor{bluchiaro}{cmyk}{1,.3,0.,0.1}
\definecolor{verdescuro}{rgb}{0.3,0.8,0.3}

\newcommand{\be}{\begin{equation}}
\newcommand{\ee}{\end{equation}}          
\newcommand{\bea}{\begin{eqnarray}}
\newcommand{\eea}{\end{eqnarray}}
\newcommand{\bc}{\begin{center}}
\newcommand{\ec}{\end{center}}

\def\cale{{\mathcal{E}}}

\newcommand{\ab}[1]{\langle #1 \rangle}

\newcommand{\ra}[1]{| #1 \rangle }

\begin{document}

\title{Spinning Energy Correlators at Next-to-Leading-Order in QCD}

\preprint{CERN-TH-2026-330}

\author{Marc Riembau}
\affiliation{Theoretical Physics Department, CERN, 1211 Geneva 23, Switzerland}
\affiliation{Theoretical Particle Physics Laboratory, Institute of Physics, EPFL, Lausanne, Switzerland}

\author{Minho Son}
\affiliation{Department of Physics, Korea Advanced Institute of Science and Technology,
	291 Daehak-ro, Yuseong-gu, Daejeon 34141, Republic of Korea}
	
\author{Dohyun Song}
\affiliation{Department of Physics, Korea Advanced Institute of Science and Technology,
	291 Daehak-ro, Yuseong-gu, Daejeon 34141, Republic of Korea}

\begin{abstract}
\noindent 
{
We present the first complete analytical results for spinning energy-energy correlators at next-to-leading order in QCD for a vector current source. We use them to consider ratios of spinning to inclusive energy-energy correlators. At leading order, the cancellation of the strong coupling in these ratios makes the perturbative QCD prediction independent of the energy scale, and only at next-to-leading order they acquire their first nontrivial scale dependence, tracing the evolution of the perturbative QCD prediction within the space bounded by positivity. 
}

\end{abstract}

\maketitle

\medskip

Energy correlators provide a powerful framework for probing the dynamics of quantum chromodynamics (QCD) through angular correlations of asymptotic energy flows~\cite{PhysRevD.17.2298,PhysRevLett.41.1585}.
In electron-positron annihilation, they offer a clean setting for investigating the structure of QCD radiation and testing perturbative predictions.  

The analytical Next-to-Leading order (NLO) calculation for an energy-energy correlator (EEC) was given in~\cite{Dixon:2018qgp}. Numerical Next-to-next-to-leading order (NNLO) in QCD was computed using the CoLoRFulNNLO~\cite{DelDuca:2016csb,Tulipant:2017ybb} and in~\cite{Gehrmann-DeRidder:2014hxk,Aveleira:2025svg}. 
Factorization for the EEC in the collinear and back-to-back limits was studied in~\cite{Dixon:2019uzg,Moult:2018jzp}.
Higher-order calculations of the EEC in the back-to-back region can be found in~\cite{Ebert:2020sfi,Aglietti:2024xwv}. 
The one-point energy correlators, which are relevant to the subsequent discussion, were extracted in~\cite{Riembau:2025wjc} from the fragmentation functions at NLO~\cite{PhysRevD.17.2298,PhysRevLett.41.1585}, NNLO~\cite{Rijken:1996ns,Rijken:1996vr,Mitov:2006wy,Blumlein:2006rr} and N$^3$LO~\cite{He:2025hin}. 

Recently, a general framework characterizing its full angular dependence in a series of spinning correlators was presented in~\cite{Riembau:2025isw}, in particular, ratios of spinning to the inclusive correlators were shown to probe the hard dynamics of the QCD using their leading-order (LO) result in QCD~\cite{Riembau:2025isw}.  Achieving precise theoretical control over these new types of observables requires calculations beyond LO. The goal of this \textit{Letter} is to present the first complete analytical results for spinning correlators at NLO in QCD.

Another important aspect of higher-order calculations of spinning correlators is their ability to track the evolution of QCD dynamics across a broad range of energy scales~\cite{Riembau:2025isw}. At high energies, asymptotic freedom renders the electromagnetic current predominantly sensitive to quark degrees of freedom. Consequently, the spinning one-point energy correlator approaches an extremal value~\cite{Hofman:2008ar}, while the corresponding two-point correlator approaches an extremal line within the positivity-allowed region~\cite{Riembau:2025isw}. At LO, however, this dynamical picture is obscured by the cancellation of the $\alpha_s$ dependence in the ratios. Our NLO calculation restores this sensitivity, uncovering the scale evolution of the two-point correlator as it departs from its LO extremal configuration and traces a nontrivial trajectory through the positivity-allowed triangle. A similar scale evolution of the one-point spinning correlator over a broad range of energies has also been established through analytical results at $\mathcal{O}(\alpha_s^3)$~\cite{Riembau:2025wjc}.

Our main analytical result is summarized in the supplemental material.  
The remainder of this paper is devoted to presenting the theoretical framework, its key ingredients, and their physical interpretation.

\smallskip
\textbf{\textit{Spinning energy-energy correlators---}}
The two-point energy correlator measured by a pair detectors $\vec{n}_1$, $\vec{n}_2$ on a state sourced by the electromagnetic vector current $J^\mu$ is defined from the four-point correlator between the currents and two energy flow operators $ \mathcal{E}_n$,
\begin{equation}
H^{\mu\nu}_{\cale\cale}\,=\,\int d^4 x e^{i q \cdot x} \langle J^{\mu\dagger}(x) \mathcal{E}_{n_1}  \mathcal{E}_{n_2} J^\nu(0)\rangle~.
\label{eq:3ptcorrelator}
\end{equation}
We can compute the correlator in Eq.~\ref{eq:3ptcorrelator} in perturbation theory by noting that the energy operator $\cale_n$ acts on multiparticle states $\ra{\alpha}$ as $\cale_n\ra{\alpha} = \sum_i E_i \delta^{(2)}(\Omega_n-\Omega_i)\ra{\alpha}$. This leads a perturbative representation of the EEC as squared matrix elements with a phase space weighted by the energy pair and a sum over all states with particles in directions $\vec{n}_1$, $\vec{n}_2$. 
Contracting it with polarization vectors defined along the current spin axis yields the density matrix $
\langle \cale_{n_1} \cale_{n_2} \rangle_{h^\prime h} \,=\, \frac{1}{\mathcal{N}}\epsilon^{*\mu}_{h^\prime} H^{\mu\nu}_{\cale\cale} \epsilon^\nu_h$ with $\mathcal{N}$ as the normalization factor. 
In the rest frame with $q^\mu=(\sqrt{q^2},\vec{0})$ and $n^\mu_{i=1,2} = (1,\vec{n}_i)$,  the density matrix is fully encoded in three tensor structures whose coefficients functions $H(z)$ have non-trivial dependence on the opening angle between two detectors, $z = (1- \vec{n}_1\cdot \vec{n}_2)/2$,
\be
H^{ab}_{\cale\cale} = H^{\mathbb{1}}_{\cale\cale}(z) \frac{\delta^{ab}}{3} + H^c_{\cale\cale}(z) C^{ab} + H^b_{\cale\cale}(z) B^{ab}~,
\ee
where two tensor structures are $C^{ab} = \frac{1}{1-z}n_c^a n_c^b - \frac{1}{3}\delta^{ab}$ and $B^{ab} = \frac{1}{z}n_b^a n_b^b - \frac{1}{3}\delta^{ab}$ with the sum of two detectors
$\vec{n}_{c} = \frac{\vec{n}_1 + \vec{n}_2}{2}$ and the relative detector $\vec{n}_{b} = \frac{\vec{n}_1 - \vec{n}_2}{2}$. Two associated coefficient functions, $H_{\cale\cale}^c(z)$ and $H_{\cale\cale}^b(z)$, are referred to as spinning correlators, which encode the EEC dynamics and depend on the angular momenta of both the detectors and the source.
They can be efficiently obtained by calculating three singlets which are three contractions of the covariant hadronic tensor with three tensors, namely $E \equiv -\eta_{\mu\nu} H^{\mu\nu}_{\cale\cale}$, $S\equiv (1-z)^{-1} n_{c,\mu} n_{c,\nu} H^{\mu\nu}_{\cale\cale}$, and $D\equiv z^{-1} n_{b,\mu} n_{b,\nu} H^{\mu\nu}_{\cale\cale}$.
This approach allows us to take advantage of the shared computational structures, particularly in identifying and organizing the relevant integral families and avoiding recomputation of their master integrals (MI), while ensuring a consistent treatment of each contribution. The inclusive and spinning EECs are given by linear combinations of them, $H^{\mathbb{1}}_{\cale\cale} = E$, $H^{c}_{\cale\cale} = 2S + D - E$, and $H^{b}_{\cale\cale} = 2D + S - E$.

The spinning correlators can be reorganized as the sum of coefficient functions of only internal angle $z$, multiplying the Wigner-$D$ matrices of three Euler angles, $\Phi$, $\Theta$, and $\phi$, solely parametrizing the global configuration of the rigid two-detector system on the celestial sphere~\cite{Riembau:2025isw}. 
\begin{equation} \label{eq:EEC:WignerD}
\begin{split}
\ab{\cale_{n_1}\cale_{n_2}}\, =\,
\frac{\text{EEC}(z)}{4\pi}\, &
\left[ 
1 +
a_{\cale\cale}^{(2,0)}(z)\left(\frac32 \sin^2\Theta-1\right) \right .
\\[4pt]
&- \left .
a_{\cale\cale}^{(2,2)}(z)\frac34 \sin^2\Theta \cos 2\phi
\right]\,,
\end{split}
\end{equation}
where the spinning ratios $a^{(j, m)}_{\cale\cale}$ are defined as $a^{(2,0)}_{\cale\cale} = (H^{c} - \frac{1}{2}H^{b})/H^{\mathbb{1}}$ and $a^{(2,2)}_{\cale\cale} = H^{b}/H^{\mathbb{1}}$ and angles $\Theta$ and $\phi$ are associated with the angular quantum numbers $j$ and $m$, respectively. 
\begin{figure}
	\centering
	\includegraphics[width=0.47\linewidth]{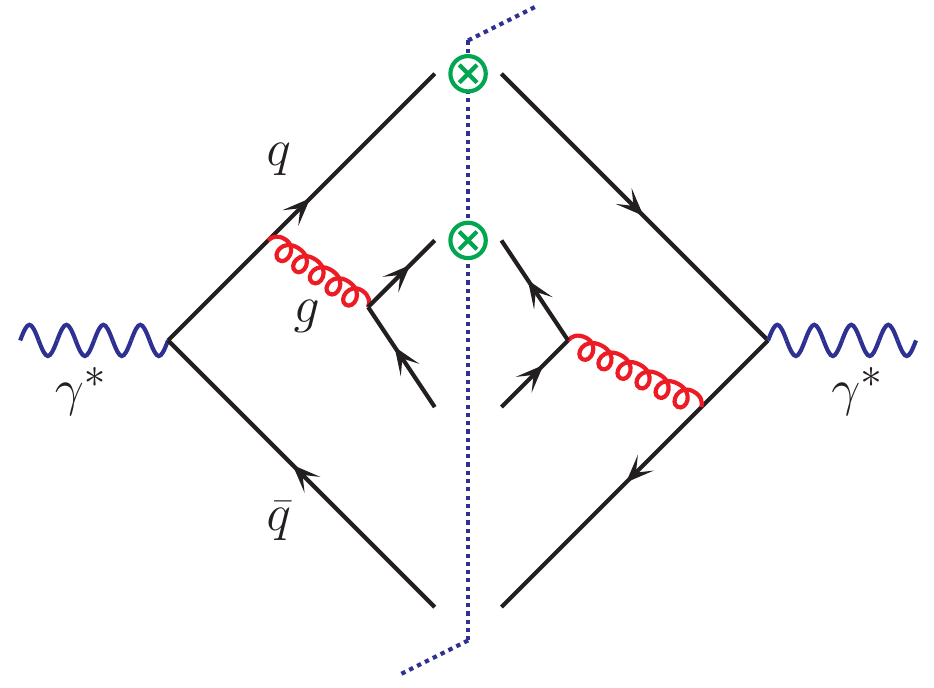}
	\includegraphics[width=0.47\linewidth]{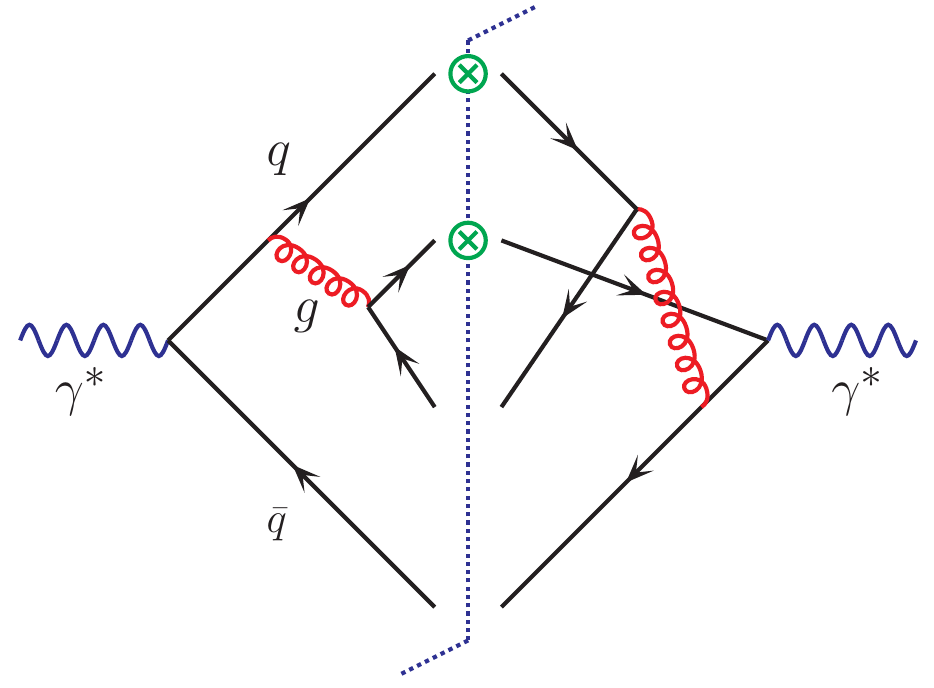}
	\\
         \includegraphics[width=0.47\linewidth]{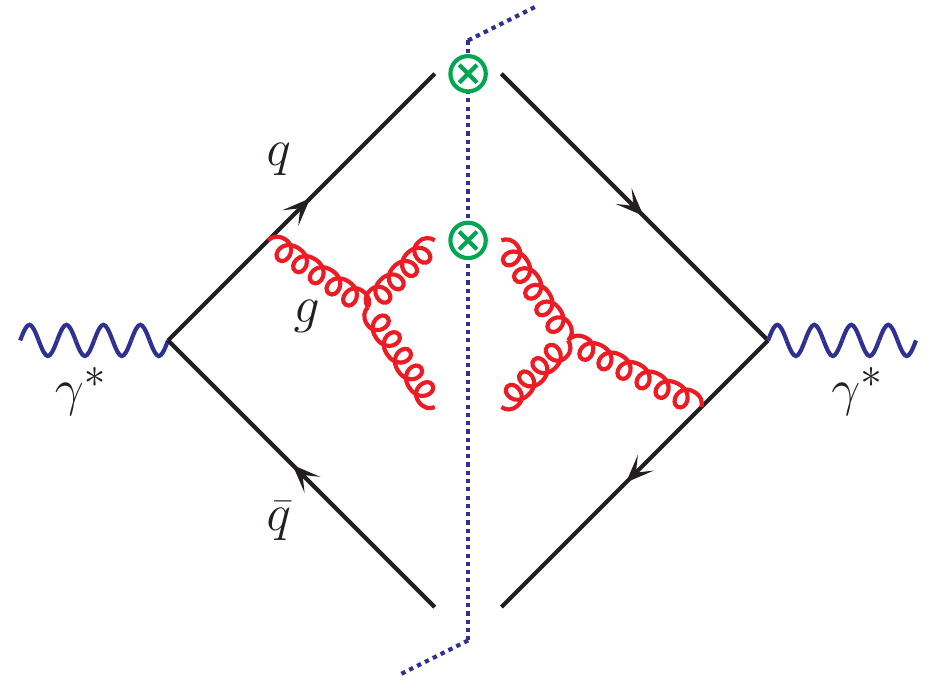}
	\includegraphics[width=0.47\linewidth]{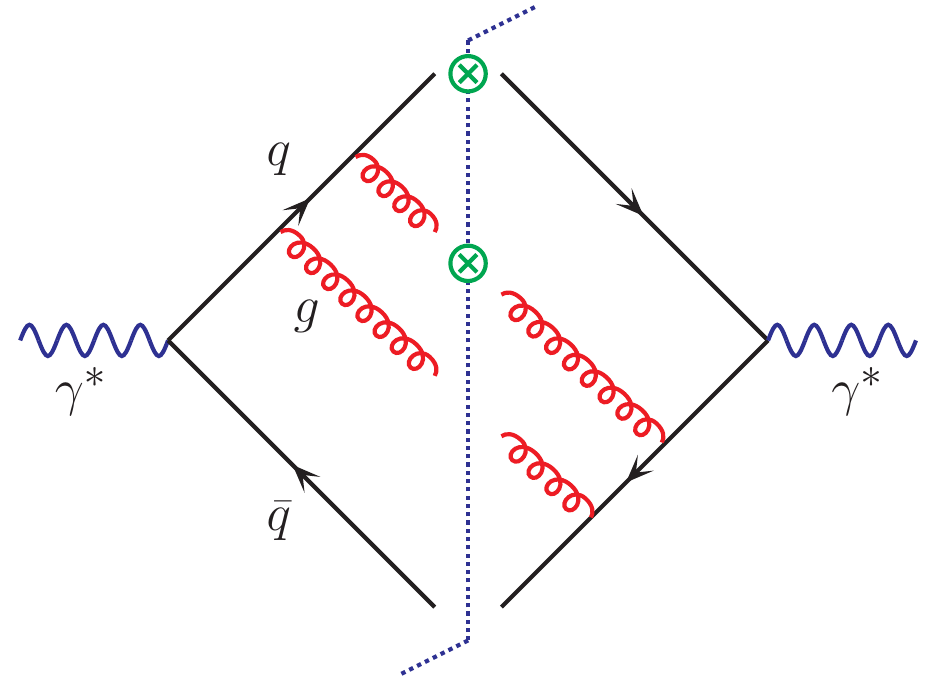}
	\\
         \includegraphics[width=0.47\linewidth]{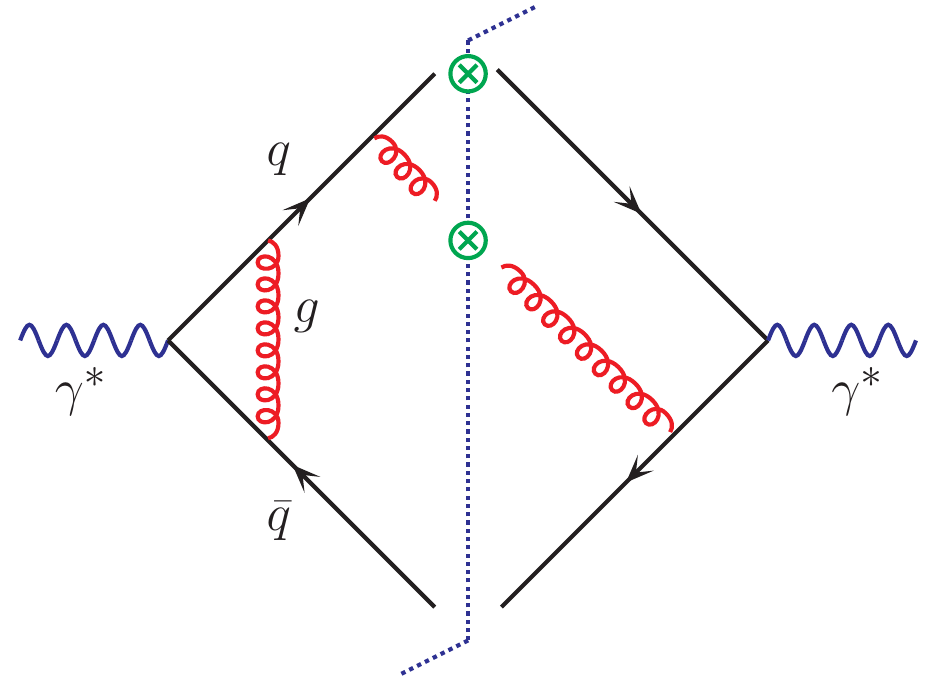}
	\caption{Example diagrams to RR (top and middle) and RV (bottom) contributions. Two green-colored circled crosses in each diagram represent insertion of two energy detectors.}
	\label{fig:RR:RV:example}
\end{figure}
The spinning ratios can be directly matched to precision collider observables, which have been shown to be insensitive to infrared physics~\cite{Riembau:2025isw}. Our NLO calculation will be essential for further improving the precision of this correspondence.
Since the tree-level Born contribution to two-point energy correlator is back-to-back with $\delta(1-z)$, the bulk contribution for $0<z<1$ starts at $\mathcal{O}(\alpha_s)$. However, the dependence on $\alpha_s$ cancels in the ratios at LO, so the spinning ratios obtained from the NLO QCD calculation receive corrections at $\mathcal{O}(\alpha_s)$. This framework was recently applied to polarized electroweak gauge bosons~\cite{Gao:2026hoj}.

\smallskip
\textbf{\textit{Perturbative calculation---}}
We compute three singlets as weighted cross sections using perturbative QCD with massless quarks and gluons. 
As a first step, we compute the hadronic tensor to keep calculations in a largely unified manner, and contractions with three tensors will be done later.
At NLO, two types of contributions exist: tree-level real-real diagrams (RR) and one-loop real-virtual diagrams (RV), as illustrated in Fig.~\ref{fig:RR:RV:example}.

\textit{RR contribution:} 
\textsc{Qgraf}~\cite{Nogueira:1991ex} is used to generate amplitudes for RR contributions from $qqqq$ and $qqgg$ and squaring them using our own code in the axial gauge, followed by symbolic calculation using \textsc{Form}~\cite{Vermaseren:2000nd}.
Each final state generates $8\times 8 = 64$ squared matrix elements.
The squared matrix elements can be re-interpreted as the unitary cut of higher-loop diagrams, namely the reverse unitarity~\cite{Anastasiou:2002yz,Anastasiou:2003yy}, by representing $\delta(p_i^2)$ for four on-shell external particles as differences of Feynman propagators with $\pm i\varepsilon$, 
$\delta(D_i) = (2\pi i)^{-1} ((D_i-i\varepsilon)^{-1} - (D_i+i\varepsilon)^{-1})$ where $D_{i=1,\cdots,4} = p_i^2$ with $p_4$ replaced with $p_4 = q - p_1 - p_2 - p_3$.
Total 128 integrals can be represented only by three-integral families, denoted by  $F_{a=1,2,3}(\vec{n})$ with $\vec{n} = (n_1, \cdots, n_9)$ representing an integral whose denominator is a product of nine kinematic invariants $D_1^{n_1} \cdots D_9^{n_9}$ with powers of $n_i$. Under permutations among four external momenta, all integrals transform into one of three integral families. They are defined by three sets of $D_i $'s whose four elements are commonly $D_{1}, \cdots, D_{4}$, and  the remaining five are chosen in terms of $s_{ij}=(p_i + p_j)^2$ and $s_{ijk}=(p_i + p_j + p_k)^2$. 
The squared amplitude is weighted by $\frac{E_i E_j}{q^2} \delta(z- z_{ij})$, the product of energies measured by two detectors $\vec{n}_i$ and $\vec{n}_j$ with the angle $z_{ij}$. Using the relation $z_{ij} = \frac{q^2(p_i \cdot p_j)}{2(q\cdot p_i)(q\cdot p_j)}$, the energy weighting can be rewritten in a covariant form, $\frac{2(q\cdot p_i)^2 (q\cdot p_j)^2}{q^4} \delta (2z (q\cdot p_i) (q\cdot p_j) - q^2 (p_i \cdot p_j))$.  For a given pair of detectors, the hadronic tensor is also projected onto three singlets $E$, $S$, and $D$. 

The delta function for the energy weighting is replaced by a difference of propagators, as mentioned above, with $D_{10} = 2z (q\cdot p_i) (q\cdot p_j) - q^2 (p_i \cdot p_j)$, and thus integral families are accordingly extended to include additional index, or $F_{a,ij}(\vec{n})$ with  $\vec{n} = (n_1, \cdots, n_9, n_{10})$ with $i,j$ to denote two detectors defining $D_{10}$. 
This leads to total $3\times 6=18$ integral families. Note that, since the previous nine denominators form a complete basis for any integral, $D_{10}$ is algebraically dependent on them. 

For each integral family $F_{a,ij}$, we use user-modified \textsc{LiteRed}~\cite{Lee:2012cn,Lee:2013mka} to construct the integral basis and generate its integration-by-parts (IBP) relations~\cite{Chetyrkin:1981qh,Tkachov:1981wb}, including an additional propagator involving $D_{10}$.
The resulting IBP relations are then passed to \textsc{Fire}~\cite{Smirnov:2008iw,Smirnov:2023yhb} for the integral reduction, expressing the integrals appearing in the squared amplitudes in terms of a finite set of master integrals (MIs), collectively denoted by $\vec{J}$, with elements $J_i$. Our choice of integral families leads to a total of 33 different MIs. The same set of MIs are universally suitable for all three singlets as our integral families were chosen at the level of the hadronic tensor before the contraction. 
We find that, in general, a different set of three integral families leads to different total number of MIs.

MIs are determined by solving the differential equations for them~\cite{Kotikov:1990kg,Gehrmann:2000zt}: the derivative of each MI with respect to $z$ can be re-expressed as a linear combination of multiple MIs via the IBP reduction.
We construct the canonical differential equation of MIs, $d\vec{f}/dz = \epsilon M(z) \vec{f}$, using \textsc{Fuchsia}~\cite{Gituliar:2017vzm} and \textsc{Epsilon}~\cite{Prausa:2017ltv}, where $\vec{f}$ is the transformed MIs via $\vec{J} = T(z;\epsilon) \vec{f}$ to keep the matrix as the $\epsilon$-factorized sum of simple poles~\cite{Henn:2013pwa}.
Taking the ansatz for the solution as $\vec{f}(z;\epsilon) = U(z;\epsilon) \vec{C}(\epsilon)$, viewing the solution as the evolved one from the boundary constant $\vec{C}$, the original MIs can be obtained order-by-order in $\epsilon$, or $\vec{J}(z;\epsilon) = T(z;\epsilon) U(z;\epsilon) \vec{C}(\epsilon) = \sum \epsilon^n J^{(n)}(z)$ through power series of individual terms in $\epsilon$. 
Finding the solution of MIs amounts to determining the unknown boundary constant $\vec{C}$. 
For this analysis, we adopt several criteria, first proposed in~\cite{Dixon:2018qgp} and further detailed in~\cite{Luo:2019nig}, from which we also borrow several techniques.
Small $z$ behaviours of MIs as $z \rightarrow 0$ can be independently obtained. Requiring the absence of unexpected singular terms beyond those anticipated leads to relations among the boundary constants. 
The limit $z\rightarrow -\infty$ of the original MIs is exploited to obtain an additional boundary condition that fixes the integration constants.
The moment matching provides additional relations among constants to determine MIs. 
For a given MI of the form $J_i = \int d\Phi_4 I(\{p \}) \delta (2z (p_i\cdot q)(p_j\cdot q) - q^2 (p_i \cdot p_j))$, where $ I(\{p \})$ represents the integrand of MI and $d\Phi_4$ is four-particle Lorentz-invariant phase space measure, 
we multiply it by $z^n(1-z)^m 2 ((p_i\cdot q)(p_j\cdot q))^{m+n+1}$ and integrate over $z$ using \textsc{HyperInt}~\cite{Panzer:2014caa}.
This resulting term can be recast using the identity, $z^n_{ij} (1-z_{ij})^m = \int_0^1 dz z^n (1-z)^m\, 2 (p_i\cdot q)(p_j\cdot q) \delta (2z (p_i\cdot q)(p_j\cdot q) - q^2 (p_i \cdot p_j))$ which leads to the following moment-matching relation,
\begin{equation}
\begin{split}
 &\int d\Phi_4 z_{ij}^n (1-z_{ij})^m ((p_i\cdot q)(p_j\cdot q))^{m+n} I(\{p \}) =
 \\
 &\int_0^1 dz z^n (1-z)^m \int d\Phi_4  I(\{p \}) 2 ((p_i\cdot q)(p_j\cdot q))^{m+n+1} 
 \\
 &\qquad \times  \delta (2z (p_i\cdot q)(p_j\cdot q) - q^2 (p_i \cdot p_j)),
\end{split}
\end{equation}
where the factor $((p_i\cdot q)(p_j\cdot q))^{m+n}$ with an appropriate power ensures the convergence of the corresponding MI.
Both sides of the relation can be expressed in terms of their MIs through the IBP reduction and expanded in $\epsilon$.
By equating both sides order-by-order in $\epsilon$, we can determine the unknown boundary constants.
This leaves only infrared singularities in RR contribution that cancel those arising in the RV contribution that we will describe next.

\textit{RV contributions: } 
The packages \textsc{FeynArts}~\cite{Hahn:2000kx} and \textsc{FeynCalc}~\cite{Mertig:1990an,Shtabovenko:2020gxv,Shtabovenko:2023idz} are used to construct the tree-level and one-loop amplitudes for $\gamma^* \rightarrow q \bar{q} g$ in $d=4-2\epsilon$ dimension. The interference between them contributes at NLO.
By undoing the contraction with the polarization vector, we obtain the vector currents at tree- and one-loop level from which we construct the hadronic tensor, before applying the energy measurement, $H^{\mu\nu}_\text{RV} = \mathcal{M}^\mu_\text{tree} \mathcal{M}^{*\nu}_\text{loop} + \mathcal{M}^\mu_\text{loop} \mathcal{M}^{*\nu}_\text{tree}$ with the sums over spins, colors, and gluon polarizations already carried out. Working with the hadronic tensor is advantageous as its computational structure universally applies to all three singlets.
By performing a tensor integral reduction, the hadronic tensor can be expressed in terms of scalar Passarino-Veltman functions~\cite{Passarino:1978jh,THOOFT1979365}. As a validation of our calculation, we contract the hadronic tensor with $-\eta_{\mu\nu}$ which leads to the unrenormalized one-loop contribution to the inclusive amplitude-squared. It is validated against the existing results in~\cite{Ellis:1980wv,Garland:2001tf}.
Having our calculation validated, $H^{\mu\nu}_\text{RV}$ are projected onto three singlets by contracting with appropriate tensors, as explained above, and they are properly renormalized.
Finally, weighting by the energy measurement $\frac{E_i E_j}{q^2} \delta(z- z_{ij})$ and integrating over the three-particle phase space yields our final results for $E$, $S$, and $D$. 

\begin{figure}[h]
	\centering
	\includegraphics[width=0.98\linewidth]{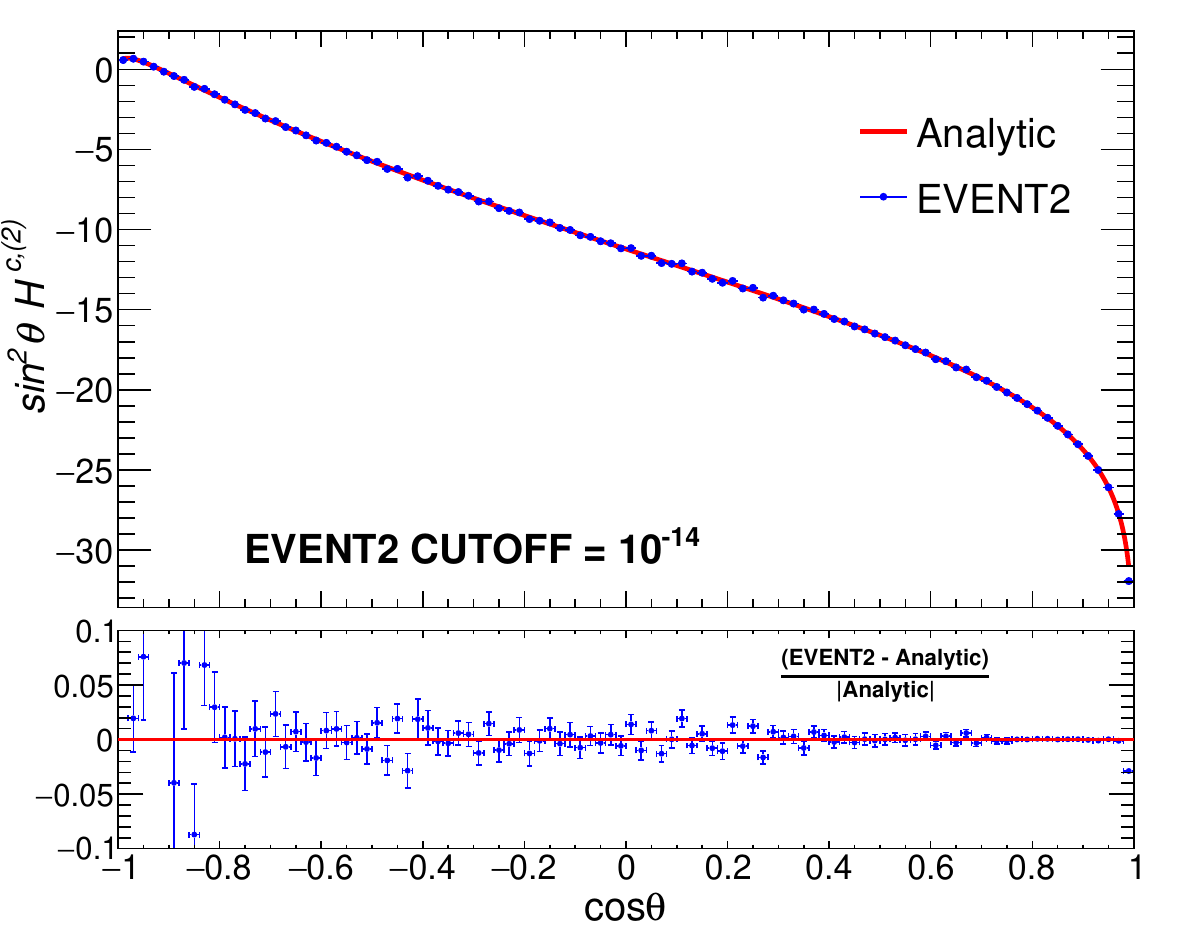}\\
	\includegraphics[width=0.98\linewidth]{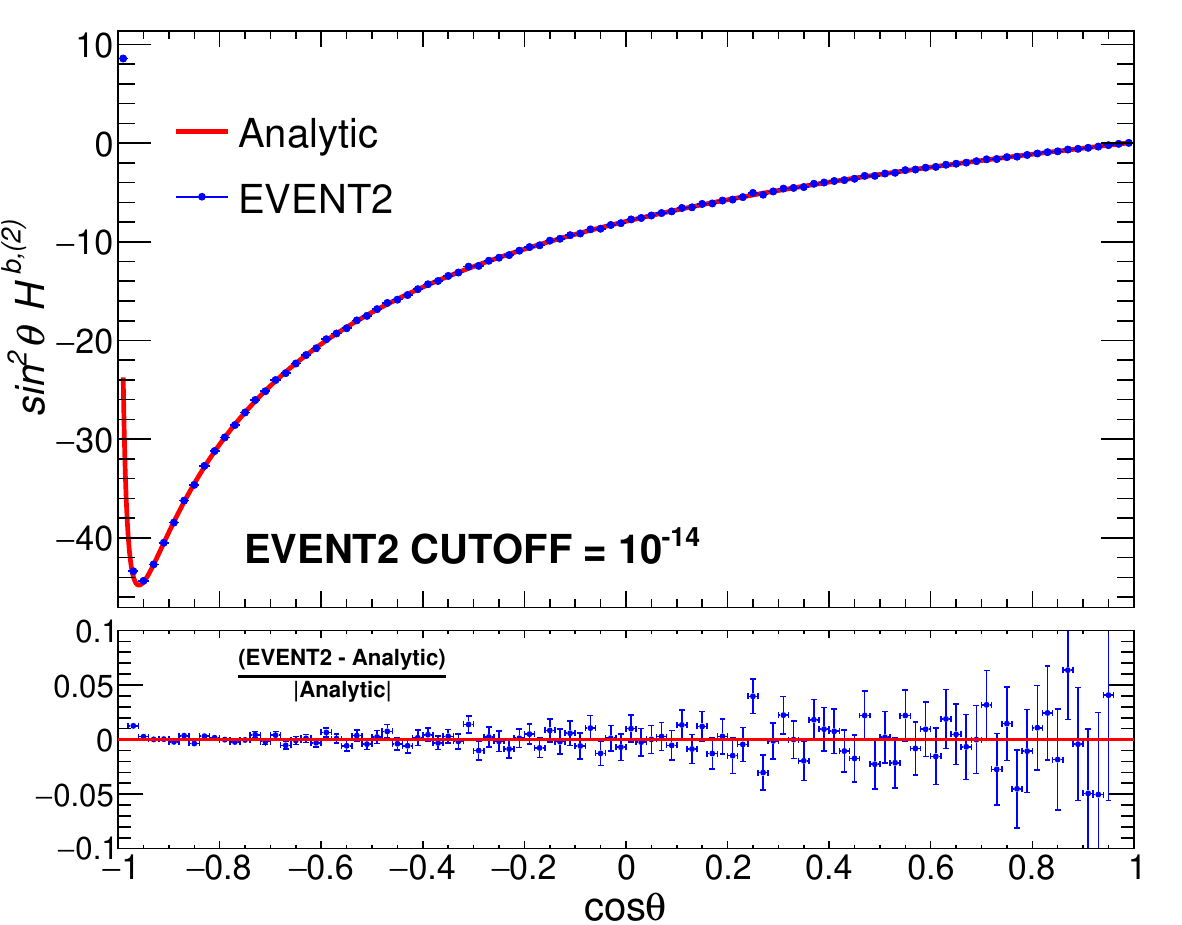}
	\caption{Our analytic spinning correlators $\sin^2\theta H^{c,(2)}(z)$ (top) and $\sin^2\theta H^{b,(2)}(z)$ (bottom) at NLO as functions of $\cos\theta = 1- 2z$ and comparison with the prediction from EVENT2 (blue dots) with one trilion samplings. }
	\label{fig:spinningECs}
\end{figure}

\smallskip
\textbf{\textit{Results---}}
The total contributions to inclusive and spinning EECs, collectively denoted by $H(z)$, expanded in strong coupling $a_s = \alpha_s/(2\pi)$, are given by
\begin{equation}\label{eq:total:EEC:mudep}
\begin{split}
  H(z) &= a_s (\mu) H^{(1)} (z)  + a^2_s (\mu)
  \\
  &\ \  \times \left ( \beta_0 \log \left (\mu/q \right ) H^{(1)} (z) +  H^{(2)} (z) \right ) + \mathcal{O} (a_s^3),
\end{split}
\end{equation}
where the QCD one-loop beta-function, $\beta_0 = 11C_A/3 - 4 n_f T_F/3$. NLO results are decomposed into three terms with different group factors,
$H^{(2)} = C_F^2 H^{(2)}_{lc} + C_F(C_A - 2 C_F) H^{(2)}_{nlc} + C_F T_F n_f H^{(2)}_{nf}$. 
The complete analytical expressions for the NLO spinning EECs, $H^{c,(2)}_{\cale\cale}$ and $H^{b,(2)}_{\cale\cale}$, decomposed into three color structures, are presented in the supplemental material, together with the inclusive EEC, $H^{\mathbb{1},(2)}_{\cale\cale}$, which serves as a validation of our calculation.
Our analytical calculation of the spinning EECs are compared with numerical predictions from EVENT2~\cite{Catani:1996jh,Catani:1996vz} with one trilion samplings: two Euler angles $\Theta$ and $\phi$ in Eq.~\ref{eq:EEC:WignerD} were extracted out of four momenta from EVENT2 output and appropriate projections lead to individual spinning EECs. The comparison is shown in Fig.~\ref{fig:spinningECs}, showing an excellent agreement.

\begin{figure}[h]
	\centering
	\includegraphics[width=1.04\linewidth]{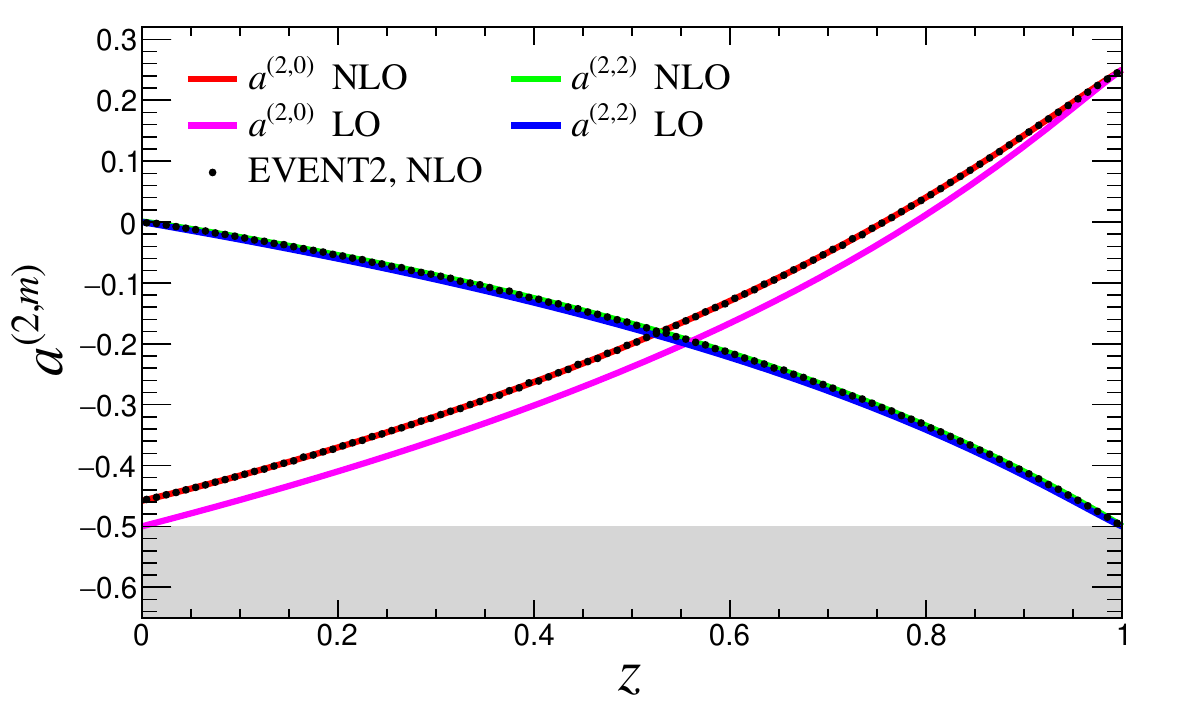}
	\caption{Analytical spinning ratios $a^{(2,m)} = a^{(2,m)}_{\cale\cale}$ as functions of $z = (1-\cos\theta)/2$ obtained by LO and NLO spinning correlators. They are overlaid with the numerical prediction from EVENT2 (NLO). $\alpha_s = 0.1181$ was used.}
	\label{fig:spin:ratios}
\end{figure}

Our NLO predictions for spinning ratios, obtained by setting the scale $\mu = q$, are shown in Fig.~\ref{fig:spin:ratios}, together with the analytical LO results and the predictions from EVENT2. 
For $a^{(2,0)}_{\cale\cale}$, the NLO corrections significantly reduce the discrepancy between the LO predictions and the Monte Carlo (MC) results after parton showering and hadronization, as reported in~\cite{Riembau:2025isw}.
In contrast, it produces only a mild correction to $a^{(2,2)}_{\cale\cale}$, indicating good perturbative convergence. 
While the LO contribution to $a^{(2,2)}_{\cale\cale}$ vanishes in the collinear limit~\cite{Riembau:2025isw}, a nonvanishing contribution arises at NLO.
Spinning ratios expanded in $\alpha_s$ and taken to the collinear limit are given by
\begin{equation}\label{eq:a22:collinear}
\begin{split}
 a^{(2,0)}_{\cale\cale} (z\rightarrow 0) &\approx - \frac{1}{2} + \frac{\alpha_s}{2\pi} \frac{ 14 C_A + 15 C_F + 2 n_f T_F}{30},
 \\[3pt]
 a^{(2,2)}_{\cale\cale} (z\rightarrow 0) &\approx \frac{\alpha_s}{2\pi} \frac{- C_A + 2 n_f T_F}{45} ,
\end{split}
\end{equation}
where the opposite relative signs in the $(2,2)$ component lead to partial cancellations, making its contribution much smaller than that of the $(2,0)$ component.
The leading contribution to $H^{b}_{\cale\cale}$ at LO is constant, suggesting that it originates from twist-four light-ray operators in the operator product expansion (OPE) of two energy flow operators. Relative to the inclusive EEC, which scales as $z^{-1}$, this constant contribution does not generate a nonvanishing $a^{(2,2)}_{\cale\cale}$. At NLO, however, the leading gluonic twist-two operator with $z^{-1}$ in the OPE~\cite{Chen:2021gdk} has a nonvanishing matrix element, giving rise to a nonvanishing constant contribution to $a^{(2,2)}_{\cale\cale}$, as shown in Eq.~\ref{eq:a22:collinear}. The coefficient of this operator, $\mathds{O}_{\tilde g}^{[3]}$, is given by $c_{\tilde g}=\gamma_{g\tilde g}(2)-\gamma_{g\tilde g}(3)+2n_f(\gamma_{q\tilde g}(2)-\gamma_{q\tilde g}(3))$, with $\gamma_{g\tilde g}(J)$ and $\gamma_{q\tilde g}(J)$ being the $J-1$ moments, $\int dx\, x^{J-1}$, of the polarized gluon splitting function into gluons and quarks, respectively \cite{Catani:1999ss}. In the collinear limit, $a^{(2,2)}_{\cale\cale}\propto c_{\tilde g}\ab{\mathds{O}_{\tilde g}^{[3]}}$, yielding the expression in Eq.~\ref{eq:a22:collinear}. 
The collinear limit of $a^{(2,0)}_{\cale\cale}$ can be obtained from the inclusive part of the OPE, which contains both gluon and quark operators $\mathds{O}_g^{[3]}$ and $\mathds{O}_q^{[3]}$. At this order of the coupling, we only need to compute the $\mathcal{O}(\alpha_s)$ contributions of the longitudinal part of the cross section, given by $\ab{\mathds{O}_g^{[3]}}_L=\ab{\mathds{O}_q^{[3]}}_L=\frac{\alpha_s}{2\pi}\frac{2C_F}{3}$. Together with the OPE coefficients, this leads to the $a^{(2,0)}_{\cale\cale}$ term in Eq.~\ref{eq:a22:collinear}. 

The back-to-back limits of spinning ratios, $a^{(2,m)}_{\cale\cale} (z\rightarrow 1)$, receive vanishing corrections at $\mathcal{O}(\alpha_s)$. It can be argued that this is true to all orders in perturbation theory and at leading power in the back-to-back limit. In this limit, the energy correlator factorizes as \cite{Collins:1981uk,Moult:2018jzp}
\begin{equation}
    \frac{1}{\sigma_{tot}}\frac{d\Sigma}{dz} = \frac18 \int_0^\infty d(b^2q^2)J_0(bq\tau)H(q)J_q(b)J_{\bar q}(b)S(b), 
\end{equation}
up to $\mathcal O(\tau^0)$ corrections, with $\tau=1-z$. Here, $J_q$ are the quark fragmentation functions, while $S$ denotes the matrix element of Wilson lines; neither depend on the polarization. The hard matrix element $H$ is the only part sensitive to the polarization, and proportional to the vector current $F(q^2)\bar q\gamma^\mu q$. Thus, the fermion current structure fixes the spinning structure and the ratio of its different contractions determines the back-to-back limit of $ a^{(2,0)}_{\cale\cale}$ and $ a^{(2,2)}_{\cale\cale}$ to all orders in perturbation theory, fixed at $(1/4,-1/2)$ at leading order in $\tau$. 

\begin{figure}[t]
	\centering
	\includegraphics[width=1.01\linewidth]{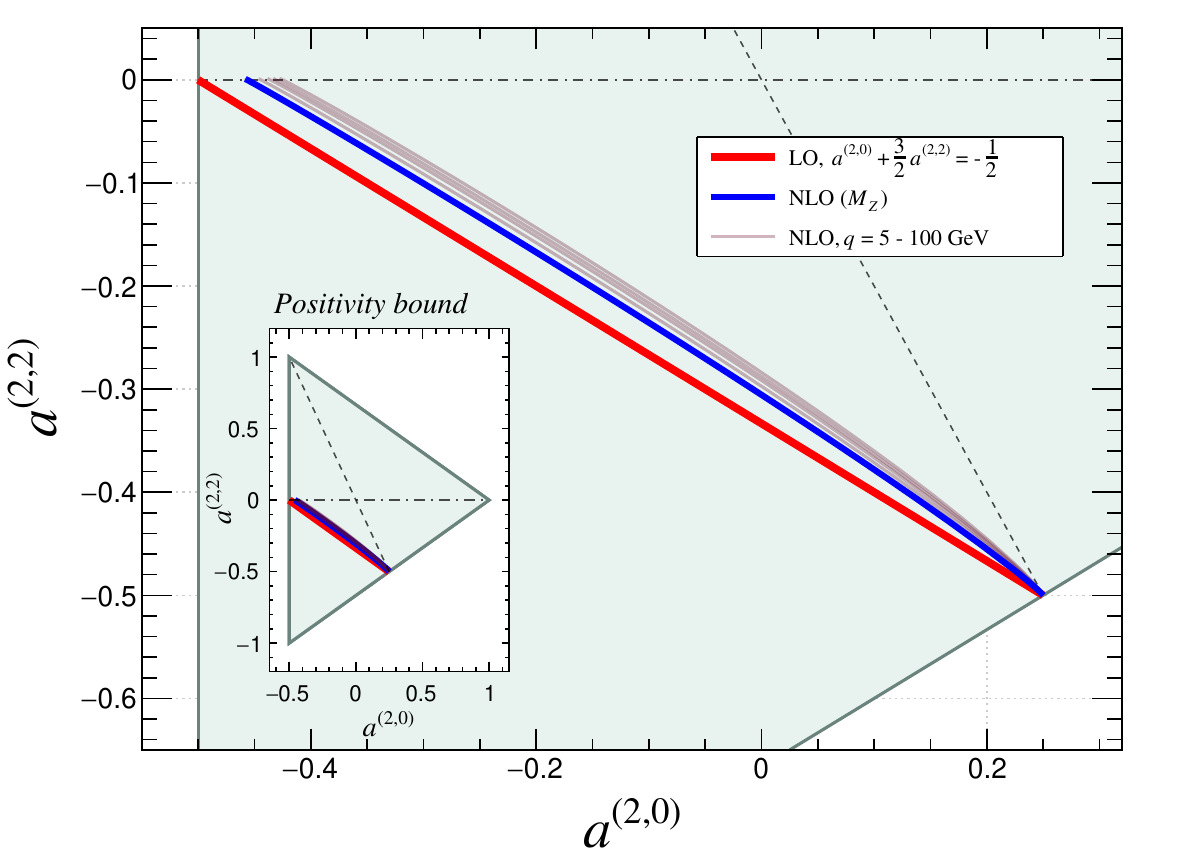}
	\caption{Two-dimensional QCD flow of spinning ratios $a^{(2,m)}$, evaluated at five selected energies (5, 7, 10, 20, 100 GeV) spanning $q=\sqrt{q^2} = 5 - 100$ GeV. Red- and blue-colored curves correspond to the analytical spinning ratios, obtained by LO and NLO spinning correlators with $\alpha_s (M_Z) = 0.1181$.}
	\label{fig:pov:triangular}
\end{figure}

\begin{figure}[t]
	\centering
	\includegraphics[width=1.04\linewidth]{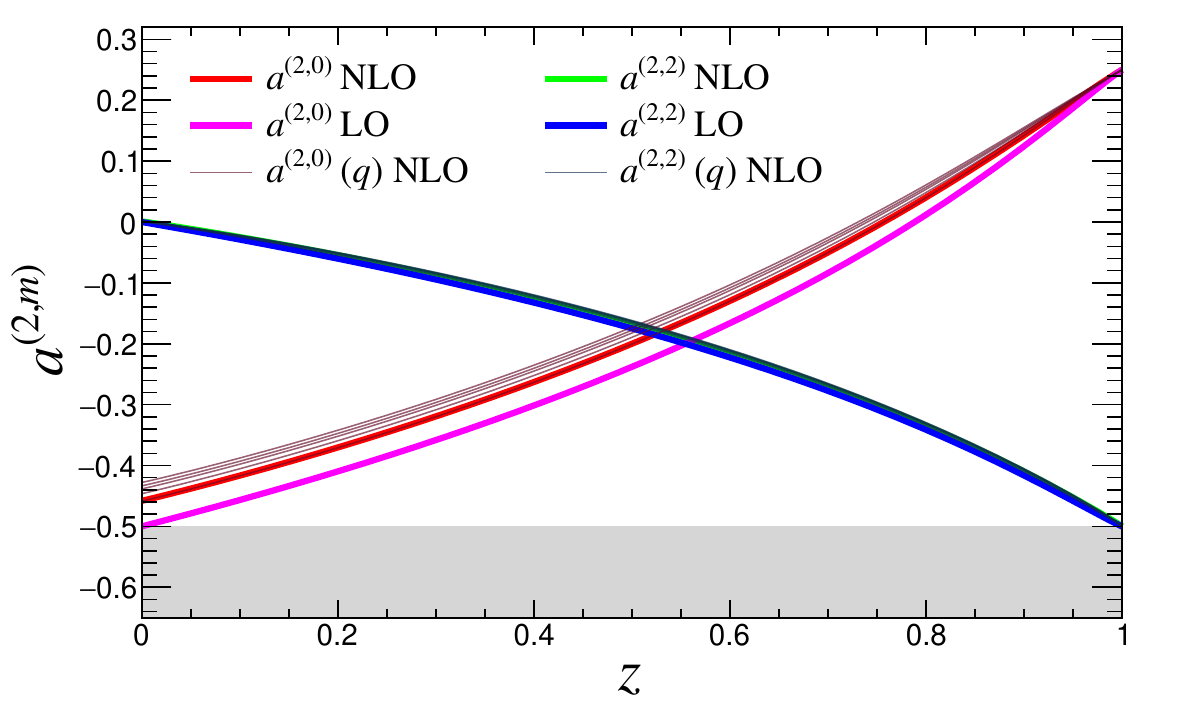}
	\caption{QCD flow of the spinning ratios $a^{(2,m)}$ as functions of $z$, evaluated at five selected energies (5, 7, 10, 20, 100 GeV) spanning $q=\sqrt{q^2} = 5 - 100$ GeV. $\alpha_s (M_Z) = 0.1181$ was used. The same analytical spinning ratios as in Fig.~\ref{fig:spin:ratios}, obtained by LO and NLO spinning correlators with $\alpha_s (M_Z)$, are plotted.}
	\label{fig:spin:ratios:flow}
\end{figure}

From the positivity perspective, including spinning EECs reveals a triangular region of allowed values, as discussed in~\cite{Riembau:2025isw} and shown in Fig.~\ref{fig:pov:triangular}. At LO, the perturbative QCD prediction lies along the line $a^{(2,0)}_{\cale\cale} + (3/2) a^{(2,2)}_{\cale\cale} = - 1/2$, connecting two boundaries of this region. As mentioned, the NLO result induces $\mathcal{O}(\alpha_s)$ corrections to spinning ratios, introducing their first nontrivial dependence on $\alpha_s$ and, consequently, their renormalization-scale ($\mu$) dependence. This offers a two-dimensional probe of perturbative QCD dynamics over a broad range of energies, with the running coupling connecting the UV regime to scales down to around a GeV, extending the role played by the spinning one-point energy correlator~\cite{Riembau:2025wjc,Riembau:2025isw}. This evolution is illustrated in Fig.~\ref{fig:pov:triangular} and in Fig.~\ref{fig:spin:ratios:flow}, where the trajectory of the perturbative QCD prediction is traced from the electroweak scale down to 5 GeV. In particular, the evolution of $a^{(2,0)}_{\cale\cale}$ in the collinear limit ($z\rightarrow 0$) is shown to move horizontally with lowering energy, with tiny deviations in the $(2,2)$ component due to the cancellations in Eq.~\ref{eq:a22:collinear}.  
The black-dotted line connecting the back-to-back limit to the vertex at $(-1/2,1)$, which corresponds to the back-to-back limit of $\pi^+\pi^-\gamma$ above the pion threshold~\cite{Riembau:2025isw}, corresponds to the region where $H^{c}_{\cale\cale}=0$. Interestingly, the tangent to the curve at $(1/4,-1/2)$ has a slope of $-2$, coinciding with the line (black-dotted) in Fig.~\ref{fig:pov:triangular}, implying that the leading power correction to $H^{c}_{\cale\cale}$ vanishes.

The mild evolutions in Fig.~\ref{fig:pov:triangular} and Fig.~\ref{fig:spin:ratios:flow} are readily understood as a consequence of the small corrections retained only up to $\mathcal{O}(\alpha_s)$. The spinning one-point energy correlator $a_\cale$ at NLO remains close to its extremal value, $a_\cale \sim -1/2 + \mathcal{O}(\alpha_s)$, over a broad range of energies, owing to the smallness of perturbative corrections~\cite{Riembau:2025wjc}. Substantial higher-order corrections would be needed to probe the region near the origin of the positivity triangle, particularly as the confinement scale is approached. Achieving this would require the spinning ratios $a^{(j,m)}_{\cale\cale}$ to be computed at N$^3$LO, corresponding to an N$^4$LO calculation of the spinning correlators, as well as having under control the power corrections. It would be interesting to investigate whether this $\alpha_s$ dependence can be used for precision measurements of $\alpha_s$.

\smallskip
\textbf{\textit{Conclusions---}}\,\,
We have provided the first complete analytical results for spinning EECs at NLO in QCD. 
With these results, we have strengthened the case for using the recently proposed spinning ratios as precision observables for QCD at colliders.

These NLO corrections to the spinning EECs also provide the first two-dimensional description of the scale evolution of interacting quarks in QCD over a wide range of energies, tracing their trajectory within the positivity-allowed triangle beyond the static leading-order picture.

Further higher-order corrections in perturbative QCD will refine this description. At the same time, a comprehensive study of spinning ratios from the perspective of low-energy QCD, potentially aided by data-driven MC methods, would be valuable for mapping out QCD evolution across the triangular region and providing a more complete picture of the two-point energy correlator across scales. 
We leave this investigation to future work.


\medskip
Acknowledgments---\, 
MS and DS were supported by the KAIST Strategic Research Program (N10260105, N10260106). 
MR is supported by the Swiss National Science Foundation under contract 200020-213104. 

Statement on AI use: No AI has been used.  

\bibliographystyle{utphys}
\bibliography{bibs}


\onecolumngrid
\newpage
\appendix

\section*{Supplementary Material}
\label{app:supplemental}
\subsection{Complete analytical results for inclusive and spinning EECs at NLO}
We present our complete analytical result for EEC at NLO in QCD in the color-decomposed form in \cite{Dixon:2018qgp}. 
\begin{align}\label{app:eq:color:decomp}
    H^{(2)} = C_F^2 H^{(2)}_{lc} + C_F(C_A - 2 C_F) H^{(2)}_{nlc} + C_F T_F n_f H^{(2)}_{nf}\quad \text{with} \quad H = H^{\mathbb{1}}_{\cale\cale}, H^c_{\cale\cale}, H^b_{\cale\cale},
\end{align}
where the superscript in $H^{(2)}$ indicates NLO corrections.
The leading color and next-to-leading color terms are distinguished by their large-$N_c$ scaling,
$C_F^2 \sim \mathcal{O}(N_c^2)$ and $C_F(C_A - 2 C_F) \sim \mathcal{O}(1)$, while $n_f$-dependent
contribution is kept separately. 
Our final results are presented in terms of $11$ transcendental functions $g_m^{(n)}$ of a weight $n$, organized according to their weights: two functions of weight one, four of weight two, and five of weight three. 
The functions appearing below differ in definition from those in~\cite{Dixon:2018qgp} and are given by
\begin{equation}
\begin{split}
    g^{(1)}_{1} &= H_{1}(z), \qquad g^{(1)}_{2} = H_{0}(z), 
    \\[2pt]
    g^{(2)}_{1} &= H_{0,1}(z) - H_{1,0}(z), \qquad g^{(2)}_{2} = H_{1,1}(z) + H_{1,0}(z),
    \\[2pt]
    g^{(2)}_{3} &= H_{1,0}(\sqrt{z}) - \frac{1}{4} H_{1,0}(z), \qquad g^{(2)}_{4} = 6 \zeta(2), 
    \\[2pt]
    g^{(3)}_{1} &= H_{0,1,0}(z) +  H_{1,1,0}(z) - H_{0,0,1}(z) - H_{1,0,1}(z) + \zeta(2) \left(H_{0}(z) + H_{1}(z)\right) -3 \zeta(3), 
    \\[2pt]
    g^{(3)}_{2} &= H_{0,0,1}(z) + H_{0,1,1}(z) - \frac{\zeta(2)}{2} H_{1}(z), 
    \\[2pt]
    g^{(3)}_{3} &= H_{1,0,1}(z) + H_{1,1,1}(z), \
    \\[2pt]
    g^{(3)}_{4} &= H_{-1,1,0}(\sqrt{z}) + H_{1,-1,0}(\sqrt{z}) + \frac{1}{4} H_{1,1,0}(z) + \frac{\zeta(2)}{2} H_{1}(z), 
    \\[2pt]
    g^{(3)}_{5} &= 6 \zeta(2) H_{0}(z) + \zeta(2) H_{1}(z) - 16 \zeta(3),
\end{split}
\end{equation}
where functions $H_{a_{1},a_{2}, \ldots, a_{n}}(z)$ with $a_i = -1, 0, 1$ denote harmonic polylogarithms (HPLs)~\cite{REMIDDI:2000} of weight $n$ and they can be handled using the \textsc{HPL} software~\cite{Maitre:2005uu}. 
They are defined recursively as 
$H_{a_{1}, a_{2}, \ldots, a_{n}}(z) = \int_{0}^{z} dt\ f_{a_{1}}(t) H_{a_{2}, \ldots, a_{n}}(t)$ 
with the integration kernels $f_{0}(t) = t^{-1}$ and $f_{\pm 1}(t) = (1 \mp t)^{-1}$. 
For the case of HPLs with only one index, they are defined as $H_{a_{1}}(z) = \int_{0}^{z} dt\ f_{a_{1}}(t)$. 
Exceptionally, for all $n$ zero indices, we define $H_{0,\ldots,0}(z) = \log^{n}(z)/n!$.

\begin{figure}
	\centering
	\includegraphics[width=0.50\linewidth]{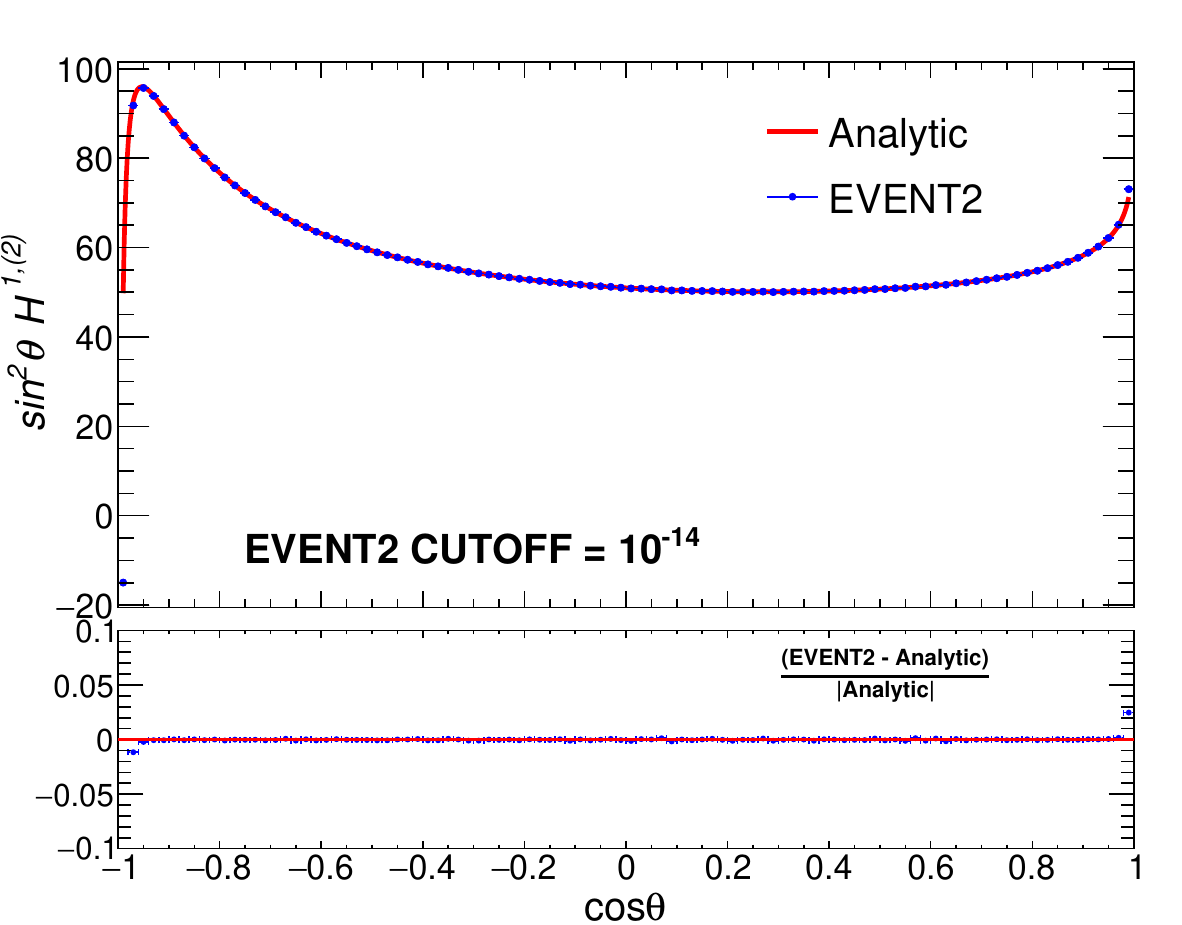}
	\caption{Our analytic spinning correlators $\sin^2\theta H^{\mathbb{1},(2)}(z)$ at NLO as functions of $\cos\theta = 1- 2z$ and comparison with the prediction from EVENT2 (blue dots) with one trilion samplings.}
	\label{fig:inclusiveECs}
\end{figure}

As an independent validation and to ensure consistency with our basis conventions, our analytical result for three components of the inclusive EEC, $H^{\mathbb{1},(2)}$ are given in Eqs.~\ref{app:eq:EEC:lc}, ~\ref{app:eq:EEC:nlc}, and~\ref{app:eq:EEC:nf}.
Although the definitions of our transcendental functions $g_m^{(n)}$ differ from those in~\cite{Dixon:2018qgp}, we confirm that our analytical NLO results are exactly identical to the results in~\cite{Dixon:2018qgp}, when their explicit definitions were substituted. We regard this as a strong validation of our procedures, ensuring their consistent and correct application to spinning EECs, as discussed in the main text. 
A similar numerical validation to that in~\cite{Dixon:2018qgp} is illustrated in Fig.~\ref{fig:inclusiveECs} with one trillion samplings. 
\vspace{6cm}

\subsubsection{Analytical result for $H^{c,(2)}_{\cale\cale}$}
\begin{equation}\small
\begin{split}
    H^{c,(2)}_{lc} &= -\frac{122400 z^6-97920 z^5-9980 z^4+2096 z^3-9163 z^2-60121 z+71026}{2880 z^4}  \\
    & +\frac{\left(244800 z^8-379440 z^7+112880 z^6+24540 z^5-2630 z^4-261 z^3-6045 z^2+4827 z+857\right) }{1440 z^5}g^{(1)}_{1}  \\
    & -\frac{\left(244800 z^8-501840 z^7+272000 z^6-1220 z^5-13928 z^4-1305 z^3-12677 z^2+34650 z-19938\right) }{1440 (1-z) z^4} g^{(1)}_{2}  \\
    & -\frac{\left(40800 z^9-93840 z^8+62520 z^7-5968 z^6-3610 z^5-78 z^4-308 z^3-1993 z^2+4902 z-2453\right) }{240 (1-z) z^5}g^{(2)}_{1}  \\
    & -\frac{\left(20 z^6-16 z^5+29 z^4+104 z^3+494 z^2-816 z+435\right) }{120 z^5} g^{(2)}_{2} +\frac{\left(257 z^2-210 z+65\right) }{240 (1-z) z^{7/2}} g^{(2)}_{3} \\
    & +\frac{\left(20400 z^5-46920 z^4+31300 z^3-3116 z^2-1685 z+35\right)}{720 (1-z) z}  g^{(2)}_{4} \\
    & -2 (1-z) \left(85 z^3-68 z^2+3\right) g^{(3)}_{1} + \frac{\left(z^2+1\right) }{2 z} g^{(3)}_{2} +\frac{\left(z^6+z^4-4 z^2+18 z-10\right)}{4 z^5} g^{(3)}_{3} ~,
\end{split}
\end{equation} 
\begin{equation}\small
\begin{split}
    H^{c,(2)}_{nlc} &= -\frac{57600 z^6-46080 z^5+508 z^4+1193 z^3-2156 z^2-12897 z+16328}{1440 z^4} \\
    & +\frac{\left(115200 z^8-178560 z^7+67520 z^6+894 z^5-2089 z^4-192 z^3-3736 z^2+6004 z-1376\right) }{720 z^5} g^{(1)}_{1} \\
    & -\frac{\left(460800 z^8-944640 z^7+569600 z^6-68960 z^5-18088 z^4-592 z^3-16677 z^2+42387 z-22848\right)}{2880 (1-z) z^4} g^{(1)}_{2} \\
    & -\frac{\left(19200 z^9-44160 z^8+31931 z^7-6477 z^6-769 z^5+293 z^4+39 z^3-975 z^2+1526 z-638\right) }{120 (1-z) z^5} g^{(2)}_{1} \\
    & +\frac{\left(91 z^6-46 z^5-45 z^4+10 z^3-200 z^2+394 z-314\right) }{120 z^5} g^{(2)}_{2} \\
    & +\frac{\left(1920 z^5-1280 z^4-1216 z^3-63 z^2+1054 z+65\right) }{480 (1-z) z^{7/2}} g^{(2)}_{3} \\
    & +\frac{\left(19200 z^6-44160 z^5+31749 z^4-6083 z^3-831 z^2+95 z+60\right) }{720 (1-z) z^2} g^{(2)}_{4} \\
    & +\frac{\left(640 z^5-1152 z^4+592 z^3-54 z^2-18 z+3\right) }{4 z} g^{(3)}_{1} +\frac{\left(2 z^2-1\right) }{4 z} g^{(3)}_{2} \\
    & +\frac{(1-z) (5 z-1)}{4 z^5}  g^{(3)}_{3} - \frac{(1-z) (z+1) \left(2 z^2+1\right) }{z^3} g^{(3)}_{4} +\frac{\left(2 z^2-1\right)}{8 z}  g^{(3)}_{5} ~,
\end{split}
\end{equation} 
\begin{equation}\small 
\begin{split}
    H^{c,(2)}_{nf} &= \frac{36000 z^6-28800 z^5-1820 z^4+200 z^3-1275 z^2-8809 z+10442}{1440 z^4}\\
    & -\frac{\left(72000 z^8-111600 z^7+36080 z^6+3900 z^5-240 z^4+23 z^3+741 z^2-3061 z+1897\right)}{720 z^5}  g^{(1)}_{1} \\
    & +\frac{\left(144000 z^8-295200 z^7+165760 z^6-10120 z^5-4800 z^4-314 z^3-749 z^2+3345 z-2244\right) }{1440 (1-z) z^4} g^{(1)}_{2}\\
    & -\frac{\left(12000 z^8-15600 z^7+3260 z^6+600 z^5+22 z^2-409 z+367\right)}{120 z^5}  g^{(2)}_{1} \\
    & +\frac{\left(z^6-2 z^2+12 z-9\right) }{6 z^5} g^{(2)}_{2} - \frac{13 (1-z) }{48 z^{7/2}} g^{(2)}_{3} +\frac{5}{12} \left(40 z^3-52 z^2+11 z+2\right) g^{(2)}_{4}\\
    & +2 (1-z) \left(50 z^3-40 z^2+2 z+1\right) g^{(3)}_{1} ~.
\end{split}
\end{equation}

\subsubsection{Analytical result for $H^{b,(2)}_{\cale\cale}$}
\begin{equation}\small  
\begin{split}
    H^{b,(2)}_{lc} &= \frac{122400 z^7-269280 z^6+161380 z^5-15612 z^4+9555 z^3-28505 z^2+50152 z-27840}{2880 (1-z) z^4} \\ 
    & -\frac{\left(244800 z^9-722160 z^8+712640 z^7-251140 z^6+16206 z^5+1145 z^4-1047 z^3-9271 z^2+20387 z-13920\right) }{1440 (1-z) z^5} g^{(1)}_{1} \\
    & -\frac{\left(489600 z^7-1199520 z^6+886720 z^5-181160 z^4-576 z^3+1626 z^2-12993 z+14445\right)}{2880 (1-z) z^3}  g^{(1)}_{2} \\
    & -\frac{\left(40800 z^8-110160 z^7+95160 z^6-26704 z^5+910 z^4-52 z^3+112 z^2+181 z+719\right)}{240 (1-z) z^4}  g^{(2)}_{1} \\
    & +\frac{\left(20 z^6+52 z^5-95 z^4+10 z^3+180 z^2-890 z+233\right) }{120 (1-z) z^4}g^{(2)}_{2} +\frac{\left(367 z^2-330 z+75\right) }{480 (1-z) z^{7/2}} g^{(2)}_{3} \\
    & +\frac{\left(20400 z^4-55080 z^3+47620 z^2-13308 z+355\right) }{720 (1-z)} g^{(2)}_{4}  \\
    & +2 z \left(85 z^3-187 z^2+119 z-20\right) g^{(3)}_{1} - \frac{(z-2) \left(z^2+1\right) }{2 (1-z) z} g^{(3)}_{2} -\frac{\left(z^6-2 z^5+z^4-2 z^3-4 z^2+14 z-14\right) }{4 (1-z) z^4} g^{(3)}_{3} ~,
\end{split}
\end{equation}    
\begin{equation}\small
\begin{split}
    H^{b,(2)}_{nlc} &= \frac{115200 z^7-253440 z^6+162296 z^5-27534 z^4+5188 z^3-16097 z^2+53057 z-35520}{2880 (1-z) z^4} \\
    & -\frac{\left(115200 z^9-339840 z^8+349760 z^7-145906 z^6+20911 z^5+314 z^4-1404 z^3-3128 z^2+13148 z-8880\right) }{720 (1-z) z^5} g^{(1)}_{1} \\
    & -\frac{\left(921600 z^7-2257920 z^6+1784320 z^5-495680 z^4+31184 z^3+4848 z^2-16011 z+21921\right) }{5760 (1-z) z^3} g^{(1)}_{2} \\
    & -\frac{\left(19200 z^8-51840 z^7+47291 z^6-16616 z^5+1845 z^4+52 z^3-z^2-134 z+298\right) }{120 (1-z) z^4} g^{(2)}_{1} \\
    & -\frac{\left(91 z^6-156 z^5+55 z^4+20 z^3-290 z^2+544 z-154\right) }{120 (1-z) z^4} g^{(2)}_{2} \\
    & +\frac{\left(3840 z^5-6400 z^4+128 z^3-953 z^2+3790 z+75\right) }{960 (1-z) z^{7/2}} g^{(2)}_{3} \\
    & +\frac{\left(19200 z^6-51840 z^5+47109 z^4-16184 z^3+1555 z^2+120\right) }{720 (1-z) z^2} g^{(2)}_{4} \\
    & -\frac{\left(640 z^5-2048 z^4+2384 z^3-1218 z^2+258 z-15\right) }{4 (1-z)} g^{(3)}_{1} -\frac{\left(2 z^2-4 z+1\right) }{4 (1-z)} g^{(3)}_{2} \\
    & -\frac{(5 z-11) g^{(3)}_{3}}{4 z^4} + \frac{\left(2 z^4-2 z^3-z^2-z-2\right)}{z^3}  g^{(3)}_{4} -\frac{\left(2 z^2-4 z+1\right) }{8 (1-z)} g^{(3)}_{5} ~,
\end{split}
\end{equation}    
\begin{equation}\small
\begin{split}
    H^{b,(2)}_{nf} &= -\frac{36000 z^7-79200 z^6+48580 z^5-5460 z^4+515 z^3-5446 z^2+10831 z-5280}{1440 (1-z) z^4} \\
    & +\frac{\left(72000 z^9-212400 z^8+212480 z^7-77860 z^6+5540 z^5+257 z^4+1211 z^3-5203 z^2+6635 z-2640\right)}{720 (1-z) z^5}  g^{(1)}_{1} \\
    & +\frac{\left(288000 z^7-705600 z^6+533120 z^5-116560 z^4-160 z^3+68 z^2+369 z-519\right) }{2880 (1-z) z^3} g^{(1)}_{2} \\
    & +\frac{\left(12000 z^8-32400 z^7+28460 z^6-8320 z^5+280 z^4+22 z^2-31 z+29\right) }{120 (1-z) z^4} g^{(2)}_{1} \\
    & -\frac{\left(z^6-2 z^5-2 z^2+4 z-3\right) }{6 (1-z) z^4}g^{(2)}_{2} +\frac{(19 z-15) }{96 z^{7/2}} g^{(2)}_{3} -\frac{\left(600 z^4-1620 z^3+1425 z^2-420 z+14\right) }{36 (1-z)} g^{(2)}_{4} \\
    & -2 z \left(50 z^3-110 z^2+72 z-13\right) g^{(3)}_{1}~.
\end{split}
\end{equation} 
%
%
%
\subsubsection{Analytical result for $H^{\mathbb{1},(2)}_{\cale\cale}$}
\begin{equation}\label{app:eq:EEC:lc}\small   
\begin{split}
    H^{\mathbb{1},(2)}_{lc} &= \frac{122400 z^7-244800 z^6+157060 z^5-31000 z^4+2064 z^3+72305 z^2-143577 z+63298}{1440 (1-z) z^4}  \\
    & -\frac{\left(244800 z^9-673200 z^8+667280 z^7-283140 z^6+48122 z^5-2716 z^4+6201 z^3-11309 z^2+9329 z-3007\right) }{720 (1-z) z^5} g^{(1)}_{1} \\
    & -\frac{\left(244800 z^8-550800 z^7+422480 z^6-126900 z^5+13052 z^4-336 z^3+17261 z^2-38295 z+19938\right) }{720 (1-z)z^4} g^{(1)}_{2}  \\
    & -\frac{\left(40800 z^9-102000 z^8+89640 z^7-32620 z^6+4530 z^5-410 z^4-326 z^3+2892 z^2-5939 z+2453\right)}{120 (1-z) z^5} g^{(2)}_{1} \\
    & +\frac{\left(4 z^7+10 z^6-17 z^5+25 z^4-96 z^3+296 z^2-211 z+87\right)}{12 (1-z) z^5}  g^{(2)}_{2} \\
    & -\frac{(11 z-1) g^{(2)}_{3}}{12 z^{7/2}} +\frac{\left(4080 z^5-10200 z^4+8972 z^3-3254 z^2+413 z-7\right) }{72 (1-z) z} g^{(2)}_{4} \\
    & +4 \left(85 z^4-170 z^3+116 z^2-31 z+3\right) g^{(3)}_{1} -\frac{\left(z^2+1\right) }{1-z}g^{(3)}_{2} -\frac{\left(z^7+z^5+8 z^3-36 z^2+42z-10\right) }{2 (1-z) z^5} g^{(3)}_{3} ~, 
\end{split}
\end{equation} 
\begin{equation}\label{app:eq:EEC:nlc}\small
\begin{split}
    H^{\mathbb{1},(2)}_{nlc} &= \frac{57600 z^7-115200 z^6+75748 z^5-17359 z^4+902 z^3+14966 z^2-27552 z+9320}{720 (1-z) z^4}  \\
    & -\frac{\left(115200 z^9-316800 z^8+321680 z^7-147846 z^6+31035 z^5-3225 z^4+3571 z^3-11322 z^2+12412 z-4880\right)}{360 (1-z) z^5} g^{(1)}_{1} \\
    & -\frac{\left(230400 z^8-518400 z^7+412960 z^6-138600 z^5+18696 z^4-742 z^3+10971 z^2-25029 z+11424\right)} {720 (1-z) z^4}  g^{(1)}_{2} \\
    & -\frac{\left(19200 z^9-48000 z^8+43571 z^7-17575 z^6+3184 z^5-315 z^4-215 z^3+1025 z^2-1623 z+638\right)}{60 (1-z) z^5}  g^{(2)}_{1} \\
    & -\frac{\left(91 z^7-235 z^6+184 z^5-15 z^4+140 z^3-721 z^2+760 z-314\right) }{60 (1-z) z^5} g^{(2)}_{2} \\
    & -\frac{\left(960 z^4-160 z^3+992 z^2+547 z+1435\right) }{120 z^{7/2}} g^{(2)}_{3} \\
    & + \frac{\left(19200 z^7-48000 z^6+43389 z^5-16985 z^4+2696 z^3-155 z^2+90 z-180\right)}{360 (1-z)z^3}  g^{(2)}_{4} \\
    & -\frac{\left(640 z^6-1920 z^5+2196 z^4-1196 z^3+318 z^2-42 z+3\right) }{2 (1-z) z} g^{(3)}_{1} - \frac{(2 z-1) \left(z^2-z+1\right) }{2 (1-z) z} g^{(3)}_{2} \\
    &  +\frac{\left(z^2-8 z+1\right)}{2 z^5} g^{(3)}_{3} +\frac{2 \left(2 z^5-z^4+2 z^3+z^2+3\right) }{z^4} g^{(3)}_{4} -\frac{(2 z-1) \left(z^2-z+1\right) }{4 (1-z) z} g^{(3)}_{5} ~,
\end{split}
\end{equation}
\begin{equation}\label{app:eq:EEC:nf}\small
\begin{split}
    H^{\mathbb{1}, (2)}_{nf} &= -\frac{7200 z^7-14400 z^6+8852 z^5-1568 z^4+48z^3+1825 z^2-4115 z+2050}{144 (1-z) z^4} \\
    & +\frac{\left(72000 z^9-198000 z^8+193040 z^7-77700 z^6+10960 z^5-100 z^4-489 z^3+3269 z^2-4801 z+1801\right) }{360 (1-z) z^5} g^{(1)}_{1} \\
    & +\frac{\left(36000 z^8-81000 z^7+60520 z^6-16650 z^5+1190 z^4+10 z^3+428 z^2-939 z+561\right) }{180 (1-z) z^4} g^{(1)}_{2} \\
    & +\frac{\left(12000 z^9-30000 z^8+25820 z^7-8760 z^6+920 z^5-152 z^3+654 z^2-889 z+367\right) }{60 (1-z) z^5} g^{(2)}_{1} \\
    & -\frac{\left(z^7+4 z^3-18 z^2+24 z-9\right)}{3 (1-z) z^5} g^{(2)}_{2} +\frac{(3 z-1) }{12 z^{7/2}} g^{(2)}_{3} -\frac{\left(600 z^4-1500 z^3+1293 z^2-438 z+46\right) }{18 (1-z)} g^{(2)}_{4} \\
    & -4 \left(50 z^4-100 z^3+66 z^2-16 z+1\right) g^{(3)}_{1} ~.
\end{split}
\end{equation}

\end{document}